\documentclass[trackchanges,  twocolumn]{aastex701}

\usepackage{xcolor}
\definecolor{cobalt}{RGB}{0,71,171}

\usepackage{amsmath}
\usepackage{multirow}

\usepackage{acronym}
\acrodef{SN}{supernova}
\acrodefplural{SN}[SNe]{supernovae}
\acrodef{SED}{spectral energy distribution}
\acrodefplural{SED}[SEDs]{spectral energy distributions}
\acrodef{ZTF}{Zwicky Transient Facility}
\acrodef{CLU}{Census of the Local Universe}
\acrodef{IR}{infrared}
\acrodef{MIR}{mid-infrared}
\acrodef{IR}{infrared}
\acrodef{BH}{black hole}
\acrodefplural{BH}[BHs]{black holes}
\acrodef{ZAMS}{zero-age main sequence}
\acrodef{MCMC}{Markov Chain Monte Carlo}
\acrodef{LSST}{Legacy Survey of Space and Time}
\acrodef{JWST}{James Webb Space Telescope}
\acrodef{PSF}{Point Spread Function}
\acrodef{MAP}{\textit{maximum a posteriori}}

\newcommand{\Msun}{$M_\odot$}
\newcommand{\DUSTY}{\texttt{DUSTY}}

\begin{document}

\title{Do black holes form inside successful explosions? Late-time mid-infrared observations disfavor fallback in nearby Type II supernovae}

\author[orcid=0009-0003-9165-9889]{Ana Lam}
\affiliation{Department of Astronomy, Columbia University, 538 W 120th Street, New York, NY 10027, USA}
\email[show]{ana.lam@columbia.edu}  

\author[orcid=0000-0002-8989-0542]{Kishalay De} 
\affiliation{Department of Astronomy, Columbia University, 538 W 120th Street, New York, NY 10027, USA}
\affiliation{Center for Computational Astrophysics, Flatiron Institute, 162 5th Avenue, New York, NY 10010, USA}
\email{kd3038@columbia.edu}

\author[orcid=0000-0003-2758-159X]{Viraj R. Karambelkar} 
\altaffiliation{NASA Hubble Fellow}
\affiliation{Department of Astronomy, Columbia University, 538 W 120th Street, New York, NY 10027, USA}
\email{vk2588@columbia.edu}

\author[orcid=0000-0001-8372-997X]{Kaustav K. Das} 
\affiliation{Center for Astrophysics $|$ Harvard \& Smithsonian, 60 Garden St., Cambridge, MA 02138, USA}
\email{kdas@cfa.harvard.edu}

\author[orcid=0000-0003-1012-3031]{Jared A. Goldberg} 
\altaffiliation{NASA Hubble Fellow}
\affiliation{Department of Astronomy, Columbia University, 538 W 120th Street, New York, NY 10027, USA}
\email{goldstar@columbia.edu}

\author[orcid=0000-0002-3099-5024]{Adam Burrows} 
\affiliation{Department of Astrophysical Sciences, Princeton University, 4 Ivy Lane, Princeton, NJ 08544, USA}
\email{burrows@astro.princeton.edu}

\author[orcid=0000-0003-1938-9282]{David Vartanyan} 
\affiliation{Department of Physics, University of Idaho, 691 Ash Street, Moscow, ID 83843, USA}
\email{dvartanyan@uidaho.edu}

\author[orcid=0000-0002-1980-5293]{Maya Fishbach} 
\affiliation{Canadian Institute for Theoretical Astrophysics, 60 St George St, University of Toronto, Toronto, ON M5S 3H8, Canada}
\affiliation{David A. Dunlap Department of Astronomy and Astrophysics, University of Toronto, 50 St George St, Toronto ON M5S 3H4, Canada}
\affiliation{Department of Physics, 60 St George St, University of Toronto, Toronto, ON M5S 3H8, Canada}
\email{maya.fishbach@utoronto.ca}

\begin{abstract}
Massive stars can end their lives in core-collapse \acfp{SN}, where neutrino-driven shocks eject the star's outer layers, or fail to, leading to complete progenitor infall and \acf{BH} formation. Between these, partial fallback is theorized, where a portion of the core falls back; observational searches have identified such peculiar \acp{SN} appearing deficient in nucleosynthetic products (like $^{56}$Ni and O) at late phases. However, dust formation can suppress late-time optical emission, mimicking these signatures. We systematically analyze the volume-limited sample of nearby Type II \acp{SN} from the \acs{ZTF} survey, plus two archival candidates (\ac{SN}\,2023rve and \ac{SN}\,2015C), to assess fallback candidates using contemporaneous optical and NEOWISE \acf{MIR} photometry. Using dust radiative-transfer modeling to recover late-time luminosity in 15 objects with contemporaneous optical and MIR detections (excluding an additional six sources that lack MIR counterparts), we update $^{56}$Ni masses. For 9/15 objects and both archival candidates, we find evidence of dust reprocessing, confirmed by a $4.6\,\mu$m excess and optical depths ($\tau>1$); when including \ac{MIR} flux, inferred $^{56}$Ni masses are a median of $\approx 1.4\times$ higher than optical-only estimates, with the lowest-yield outliers revised upward by $\approx 4.5\times $. Corrected $^{56}$Ni masses reconcile fallback candidates with the normal population at comparable explosion energies, disfavoring older theoretical fallback models with extreme ($\gtrsim 50\times$) $^{56}$Ni suppression, whereas recent models with smaller deficits remain viable. We highlight that late-time IR observations will be critical for identifying and assessing fallback \ac{SN} candidates in the \acs{LSST} era and mapping \ac{BH} formation in \acp{SN}.
\end{abstract}



\section{Introduction} 

\setcounter{footnote}{0}
The formation of stellar-mass \acfp{BH} from the deaths of massive stars (born with $\gtrsim 8$\,\Msun) remains an open question, despite a growing population of observed stellar-mass \acp{BH} from X-ray binaries \citep{Corral-Santana:2016}, gravitational-wave mergers \citep{GWTC5}, and astrometric \citep{El-Badry:2024} and microlensing \citep{Sahu:2022} surveys. A large body of theoretical work \citep{Fryer:1999, Janka:2007, Burrows:2025} suggests that stellar-mass \acp{BH} form from the fallback of a significant fraction of the stellar core onto a newborn compact object: for the most common core-collapse \acfp{SN}, Type IIPs, the iron core of a red supergiant progenitor initially collapses into a proto-neutron star, powering a luminous burst of neutrinos that can drive an outward shock  \citep{Woosley:2005, Burrows:2021, Janka:2025}. 

In many cases, this neutrino-driven shock succeeds in ejecting the outer stellar material, producing a luminous \ac{SN}, even as sufficient fallback of ejecta drives the proto-neutron star's mass above the maximum neutron star mass, forming a \ac{BH} \citep{Fryer:2006}. In other cases, the neutrino-driven shock fails to reenergize and stalls. The proto-neutron star continues to accrete directly from the infalling progenitor material, exceeds the maximum neutron star mass, and collapses further, leading to the formation of a \ac{BH} \citep{OConnor:2011}, with little to no material ejected \citep{Lovegrove:2013}. The dichotomy between successful explosions and failed explosions has been proposed to explain a possible gap in the binary \ac{BH} mass distribution \citep{Disberg:2023}.\footnote{The more recent gravitational-wave catalogs do not find significant evidence for such a gap between $\sim$14 and 22 \Msun\ \citep{Abac:2026}.} However, the boundary between these two scenarios of \ac{BH} formation is unlikely to be sharp \citep{Janka:2022}, and it has long been proposed that there may be cases of incomplete or partial fallback, in which a significant fraction of the inner core remains bound and falls back onto the \ac{BH} remnant \citep{Colgate:1971, Fryer:1999, Perna:2014}. Such a scenario has been explored in three-dimensional hydrodynamic simulations of fallback accretion to explain the formation of heavy binary neutron star systems (GW190425) and light black hole-neutron star systems (GW200115) \citep{Vigna-Gomez:2021}. 


Observationally, the signatures of \ac{BH} formation have been primarily investigated through searches for disappearing stars resulting from the failed \ac{SN} scenario \citep{Kochanek:2008}. Surveys monitoring millions of stellar progenitors in nearby galaxies over the past two decades have led to the identification of two promising candidates: NGC\,6946-BH1 in the galaxy NGC\,6946 \citep{Adams:2017} and M31-2014-DS1 in the Andromeda galaxy \citep{De:2026a}. 
On the other hand, inferring \ac{BH} birth inside \acp{SN} via partial fallback remains more challenging, as the luminous explosion conceals the inner fallback region from direct observation in early phases. Only as the transient fades do the inner regions of the ejecta become visible at later phases, potentially revealing signatures of a newborn \ac{BH} \citep{Patnaude:2011,Balberg:2000}.

Such observational signatures can be diverse, ranging from faint radioactive emission due to a deficit in nucleosynthetic products lost in partial fallback \citep{Turatto:1998, Woosley:1996, Moriya:2010, Rosowsky:2026}, to centralized heating reshaping the light curve \citep{Dexter:2013,Matsumoto:2025}, to long-lived X-ray emission resulting from \ac{BH} accretion \citep{Balberg:2000, Wang:2018}. Observational claims for such fallback events have included the historical candidates \acp{SN}\,1994W \citep{Sollerman:1998}, 1997D \citep{Turatto:1998, Zampieri:1998a}, 1999br \citep{Zampieri:2003} and 2008ha \citep{Moriya:2010}, all of which show very low $^{56}$Ni yields, together with more recent events including \ac{SN}\,2021wvw \citep{Teja:2024}, which experiences a short plateau duration indicative of a small ejecta mass coupled with a very steep drop-off in luminosity at the end of the plateau, and \ac{SN}\,2023rve \citep{Rosowsky:2026}, which lacks [O I] emission at late times. In one of the largest volume-limited studies of nearby Type IIP \acp{SN}, \citet{Das:2026a} identify five candidates in a sample of 129 objects that show evidence of peculiarly faint late-time luminosity, indicating possible fallback events. 

Despite tentative evidence for \ac{BH} formation via fallback, these studies mostly utilize optical data and lack \ac{IR} observations. Dust formation remains a viable alternative explanation for suppressing optical luminosity at late phases, mimicking the appearance of a fallback event \citep{Sollerman:1998, Rosowsky:2026, Pastorello:2004, Rodriguez:2021}.  Dust is known to form in the ejecta of Type IIP \acp{SN} \citep{Wooden:1993, Sugerman:2006, Sarangi:2013, Rho:2018, Dwek:2019, Tinyanont:2019}, which can lead to lower inferred $^{56}$Ni masses when measuring the bolometric tail luminosity from observations at optical wavelengths alone; similarly, dust formed in the inner ejecta can obscure the oxygen-rich emitting region, suppressing [O I] emission \citep{Dessart:2025}. For the scarce individual cases where \ac{IR} observations have been available (e.g., \citealt{Rodriguez:2021, Andrews:2010, Inserra:2011}), including the \ac{IR} luminosity can increase the inferred $^{56}$Ni mass by $\gtrsim 5\times$ compared to estimates from optical data alone. 

A systematic, large-scale study to conclusively search for fallback events therefore requires \acf{MIR} coverage (where newly formed hot dust emits; \citealt{Tinyanont:2016}) at late phases. While the lack of large-scale \ac{IR} time-domain capabilities has previously limited such an exercise, the emergence of new instrumentation (e.g., \citealt{De:2020}) and data-processing techniques (e.g., for NEOWISE data; \citealt{Myers:2024, Mo2025}) is now enabling \ac{IR} population studies of nearby \acp{SN} at late phases. 

In this work, we present a systematic analysis of the volume-limited sample of nearby Type IIP \acp{SN} from the \ac{ZTF} \citep{De2020, Das:2026a} with serendipitous late-time observations from the NEOWISE survey. Using this dataset, we estimate robust $^{56}$Ni masses that account for dust formation in late-time luminosity, and distinguish genuine fallback events from dust-forming \acp{SN}. We particularly focus on the fallback candidates proposed in \citet{Das:2026a}, together with serendipitous archival NEOWISE observations of \ac{SN}\,2023rve and \ac{SN}\,2015C --- which were recently identified as fallback candidates  \citep{Rosowsky:2026}. We describe our optical and \ac{MIR} data, along with our sample selection, in Section~\ref{sec:data}. Section~\ref{sec:modeling} details our radiative-transfer modeling approach and $^{56}$Ni-mass derivation method. We discuss our results in Section~\ref{sec:results}, together with their implications for the landscape of theoretical models as well as identification techniques with exquisite late-time photometry of \acp{SN} in the era of the \ac{LSST}, in Section~\ref{sec:discussion}.

\section{Data} \label{sec:data}
\begin{figure*}[t]
    \centering
    \includegraphics[width=\textwidth]{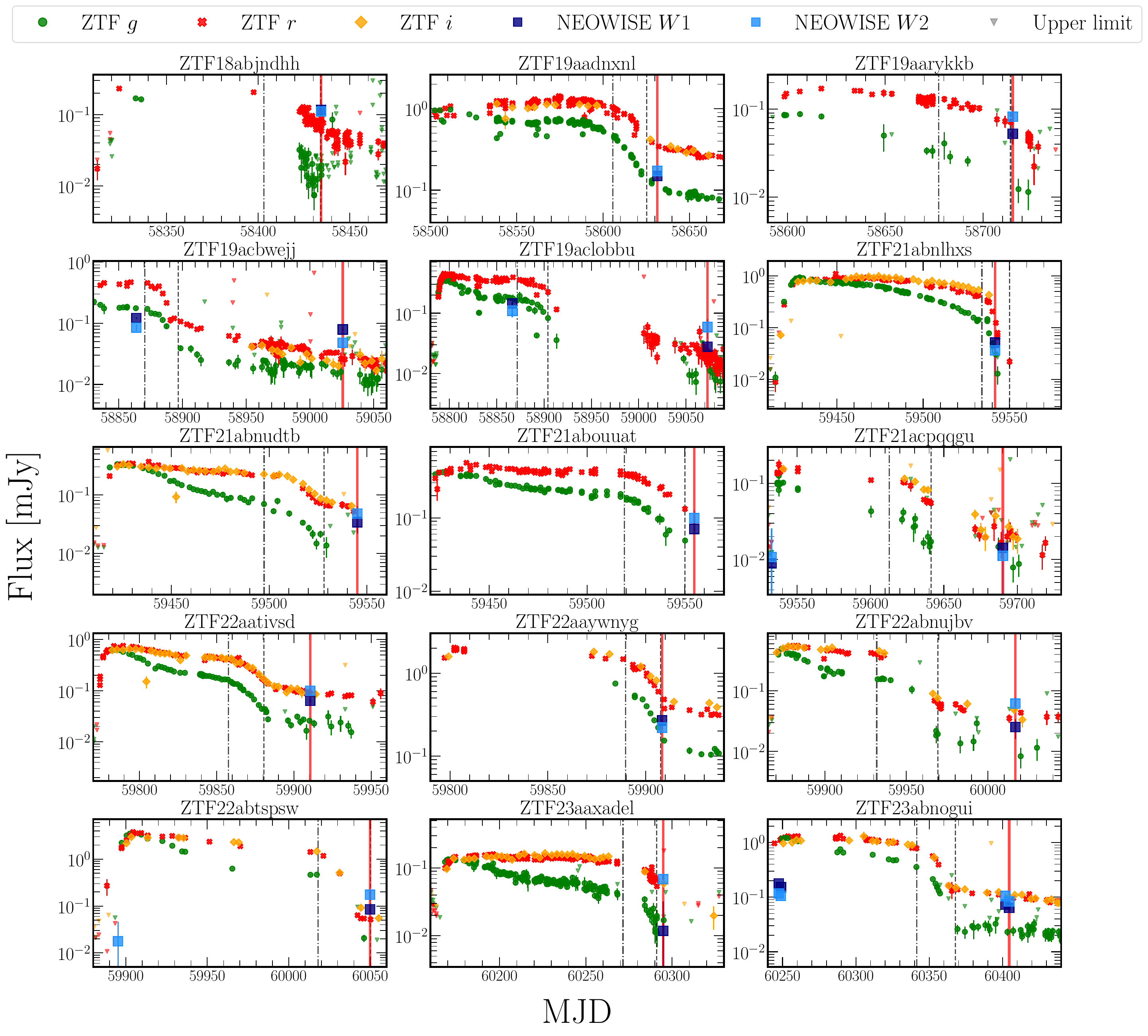}
    \caption{Multi-band light curves of the 15 Type IIP \acp{SN} in our sample. \ac{ZTF} forced-photometry flux densities in the $g$ (green circles), $r$ (red crosses), and $i$ (orange diamonds) bands are shown alongside WISE $W1$ (dark blue squares) and $W2$ (light blue squares) flux densities. $3\sigma$ upper limits are shown as downward-pointing triangles. WISE fluxes have been parity-dependent baseline-subtracted using pre-explosion photometry. Black vertical lines indicate plateau end (dash-dot) and tail onset (dashed) as defined by \citet{Das:2026a}, and the red vertical line marks the epoch of the \acs{SED} fit shown in Figure~\ref{fig:SEDs}.}
    \label{fig:lightcurves}
\end{figure*}

We anchor our analysis using the systematic, volume-limited ($<200$\,Mpc) sample of nearby Type IIP \acp{SN} presented by \citet{De2020, Das:2026a}. The optical forced-photometry measurements in the $g$, $r$, and $i$ bands are taken from \citet{Das:2026a}; further details on the sample-selection criteria and optical photometry can be found in \citet{Das:2026a}. We supplement the optical photometry with observations in the $W1$ ($3.4 \ \mu\text{m}$) and $W2$ ($4.6 \ \mu\text{m}$) bands from the NEOWISE all-sky \ac{MIR} survey \citep{Wright:2010,Mainzer:2011}. NEOWISE observed the entire sky between 2014 and 2024 with a cadence of six months. Our choice to use the \ac{ZTF} \ac{SN}\,IIP sample is motivated by i) the complete temporal overlap with NEOWISE observations, ii) the systematic, volume-limited design that allows us to probe events across the luminosity function and iii) high spectroscopic completeness without bias towards events with unusual properties.

We perform forced \ac{PSF} photometry on NEOWISE difference images using the custom pipeline of \citet{De2026_WTP}, based on the ZOGY image-subtraction method \citep{Zackay:2016}. A correction method for the NEOWISE photometry based on quiescent baseline flux is applied, with further details provided in Appendix~\ref{app:paritybaselinesubtraction}. Foreground extinction corrections are not applied, as they are negligible at \ac{MIR} bands. Since the goal of our work is to quantify the role of dust in estimating $^{56}$Ni masses during the radioactive tail phase, we focus on 20 \acp{SN} from \citet{Das:2026a} that are detected in NEOWISE data (S/N $>2$ in $W1$ or $W2$) at epochs after the midpoint of the plateau-to-tail transition. After visual inspection of the optical and \ac{MIR} light curves, we select the 15 \acp{SN} that have i) well-defined optical radioactive tails based on \ac{ZTF} data, and ii) detections in at least four bands ($>3\sigma$ in \ac{ZTF} $g$, $r$, $i$ bands, or $>2\sigma$ in WISE $W1$, $W2$ bands) within a $\Delta t=5$-day window of the WISE observation epoch.

The light curves of the 15 \acp{SN} which constitute our final sample are presented in Figure~\ref{fig:lightcurves}, together with the \acf{SED} epoch used for analysis. In particular, our sample includes two fallback candidates reported in \citet{Das:2026a} that feature the steepest plateau-to-tail magnitude drops. In addition, we searched NEOWISE data for other fallback candidates reported in the literature. Two archival candidates for fallback \acp{SN} (\ac{SN}\,2023rve and \ac{SN}\,2015C) lack [O I] emission, attributed to the fallback of oxygen-rich material onto the compact object remnant. These \acp{SN} have coincidental WISE observations, alongside forced photometry from the ATLAS survey \citep{Tonry:2018}, during the radioactive tail. We carry out a similar analysis on these objects. For \ac{SN}\,2015C, we fit to the late-time optical spectrum presented in \citet{deJaeger:2019} scaled to a broadband ATLAS photometric detection since flux calibration in spectroscopy is subject to severe slit losses.

\section{Modeling}\label{sec:modeling}

\begin{figure*}[!ht]
    \centering
    \includegraphics[width=\textwidth]{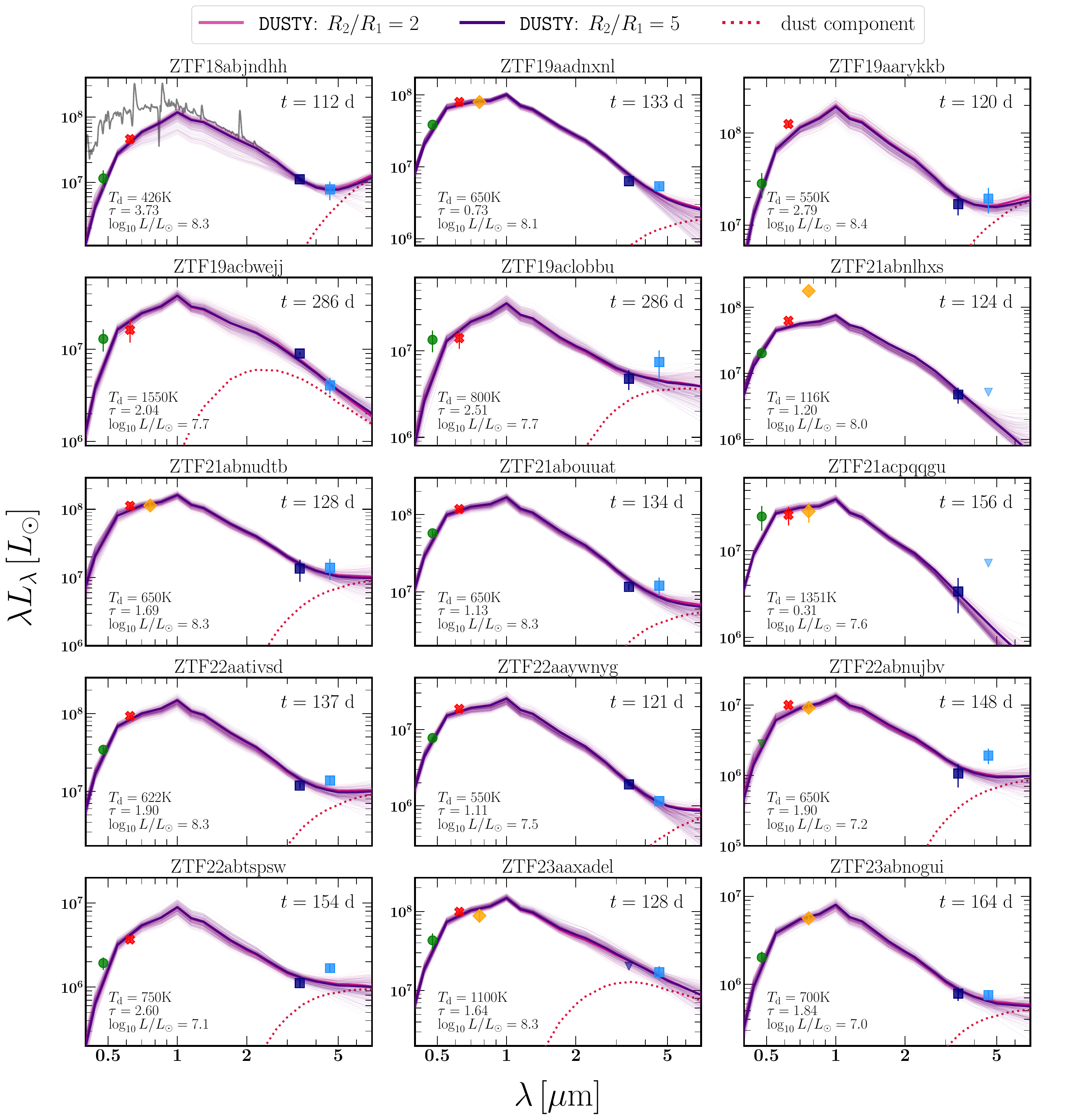}
    \caption{Optical-to-\ac{MIR} \acp{SED} of the 15 Type IIP \acp{SN} at the tail-phase epoch indicated in each panel. \ac{ZTF} $g$, $r$, and $i$ bands and WISE $W1$ and $W2$ photometry formatted as in Figure~\ref{fig:lightcurves}; triangles denote $3\sigma$ upper limits. All photometry is shown as $\lambda L_\lambda$. Lines show the \acs{MAP} solution and 150 posterior draws from \DUSTY~models fit to a Nugent Type IIP spectral template attenuated and re-emitted by a silicate dust shell, for shell thicknesses $R_2/R_1=2$ (magenta) and  $R_2/R_1=5$ (dark purple). The dotted red curve shows the dust emission component of the $R_2/R_1=2$ \acs{MAP} model. For ZTF18abjndhh, the gray spectrum shows the unprocessed (no-dust) Nugent template at the same phase, scaled by the \acs{MAP} amplitude. \acs{MAP} parameter values for the $R_2/R_1=2$ model for each \ac{SED} are annotated. The phase $t$ is measured from the estimated explosion epoch.}
    \label{fig:SEDs}
\end{figure*}

\begin{figure*}[!ht]
    \centering
    \includegraphics[width=\textwidth]{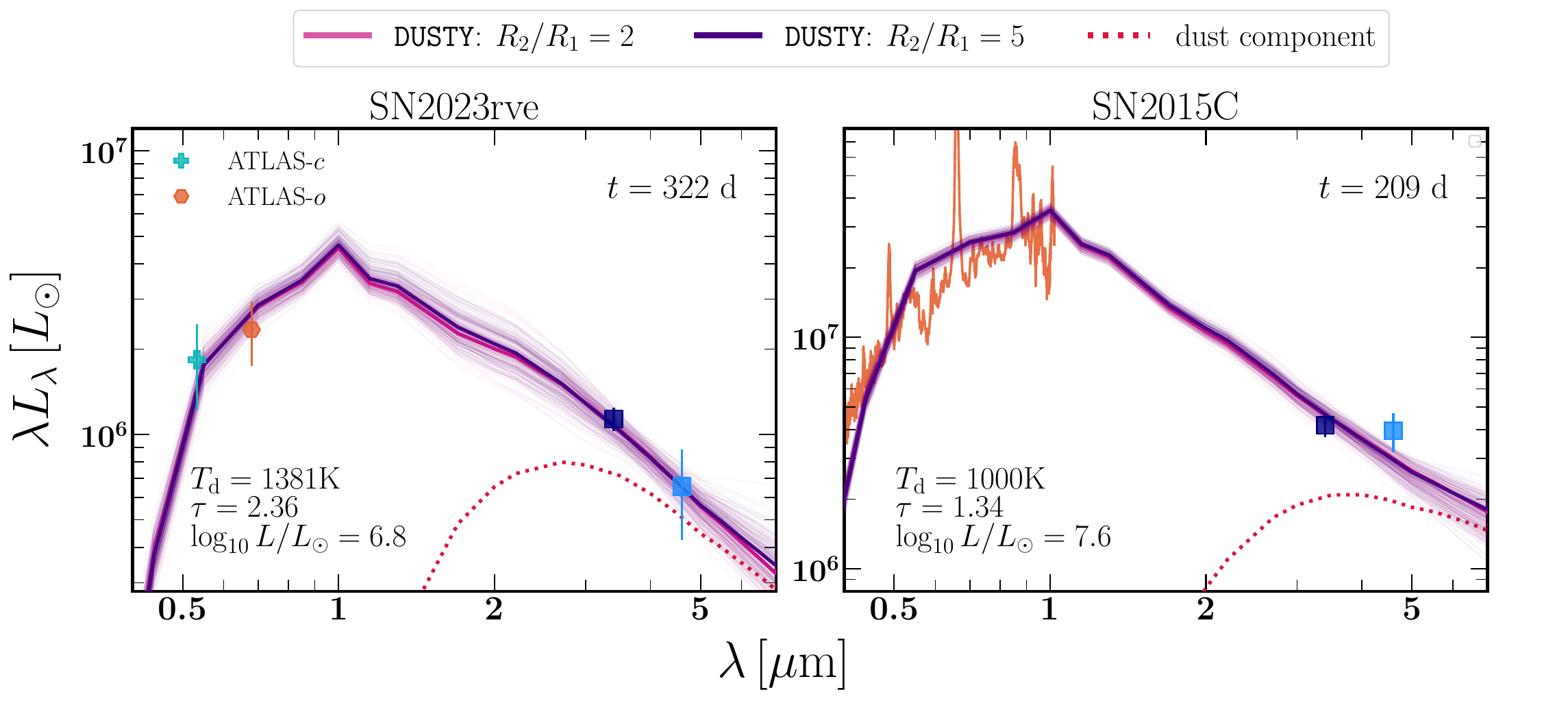}
    \caption{Optical-to-\ac{MIR} \ac{SED} of SN2023rve and SN2015C at the tail-phase epoch indicated in each panel. ATLAS photometry in the $c$ (cyan plus) and $o$ (orange hexagon) bands are shown alongside WISE $W1$ and $W2$ detections.
    For SN2015C, the nebular spectrum ($t=224 \ \text{d}$) from \citet{deJaeger:2019} (orange) scaled to an ATLAS-$o$ detection is shown. All photometry is shown as $\lambda L_\lambda$.}
    \label{fig:SEDs_adhoc}
\end{figure*}

To self-consistently measure the effects of dust formation and derive the late-time bolometric luminosity, we model the optical-to-\ac{MIR} \acp{SED} with the radiative-transfer code \DUSTY\ \citep{Ivezic:1997}. Within \DUSTY, we adopt a model configuration consisting of a central source surrounded by a spherically symmetric dust shell. Since \DUSTY\ is scale-invariant, the radial coordinates of the model are expressed relative to the radius of the inner shell: $r=R/R_1$, where $R_1$ is the inner-shell radius. We assume a pure silicate composition \citep{Draine:1984} and a grain-size distribution following the MRN power law \citep{Mathis:1977}. We fit the data using two values for the shell thickness, $R_2/R_1=2$ and $5$, where $R_2$ is the outer-shell radius, and a density profile $\eta(r) \propto r^{-2}$.

To model the central source, we use the Nugent Type IIP spectral template \citep{Baron:2004}, available at \url{https://c3.lbl.gov/nugent/nugent_templates.html}. We append this template with a Rayleigh-Jeans extension into the \ac{MIR} and calibrate it to the phase of each \ac{SED} epoch. The free parameters are then the dust temperature ($T_\text{d}$), the optical depth of the dust shell at $0.55 \ \mu\text{m}$ ($\tau$), and the total luminosity ($\log_{10} L$) set by the flux normalization of the model \ac{SED}. We sample the posterior distribution over these parameters with the \ac{MCMC} sampler \texttt{emcee} \citep{emcee-Foreman-Mackey-2013}, using a $\chi^2$-based likelihood.
To make sampling tractable, we evaluate models with a fast emulator for \DUSTY\ \acp{SED}, built by pre-computing outputs on a regular grid in $T_\text{d}$, $\log_{10} \tau$, and phase, and linearly interpolated in log-\ac{SED} space. The emulator achieves median fractional errors of $\lesssim 0.04\%$ at observed band wavelengths and $\lesssim 0.01\%$ in the integrated luminosity, validated against independent \DUSTY\ runs for randomly drawn, off-grid values of $T_\text{d}$ and $\tau$.

Due to the unique systematics between the ZTF and NEOWISE photometry, we apply a uniform fractional uncertainty of $10\%$ to each detection, weighting all bands equally. We adopt uniform priors within the following bounds: $T_\text{d} \in [50, 2000] \ \text{K}, \ \log_{10}\tau \in [-2, 1.5]$, and a uniform prior on $\log_{10} L$ $\pm3$ dex around the best-fit model from a pre-computed \DUSTY\ grid. We run 64 walkers for $1.5\times 10^{5}$ steps, discarding the first $10^{4}$ as burn-in. To verify convergence, we visually inspect the posterior sampling chains and confirm that the integrated autocorrelation times are $\gtrsim 150\times$ shorter than the post-burn-in chain lengths. For each \ac{SED}, we fit both shell thicknesses and adopt the difference in the recovered $\log_{10} L$ values as a systematic uncertainty, which we combine in quadrature with the statistical uncertainties from the \ac{MCMC} posterior.

To determine the $^{56}$Ni mass from the bolometric tail luminosity, we 
assume that the late-time luminosity follows the radioactive heating from the $^{56}$Ni$\rightarrow^{56}$Co$\rightarrow^{56}$Fe decay chain, $L_\text{bol}(t)=Q_\text{Ni}(t)$, with complete $\gamma-$ray trapping during the tail epoch (given that $\gamma$-ray leakage is expected to be negligible in massive stellar explosions; \citealt{Nagy:2016}). Following \citet{Goldberg:2019}, we adopt the \citet{Nadyozhin:1994} heating rate:
\begin{equation}\label{eq:nimass}
\begin{split}
    Q_\text{Ni} = \frac{M_\text{Ni}}{M_\odot}(6.45e^{-t/8.8 \ \text{days}}+ 1.45 e^{-t/111.3 \ \text{days}}) \\ \times 10^{43} \ \text{erg s}^{-1},
\end{split}
 \end{equation}
where $t$ is the time since explosion. This is a conservative estimate; relaxing the assumption of complete trapping would further increase the estimated $^{56}$Ni yield. 

\section{Results} \label{sec:results}

\begin{figure*}[!ht]
    \centering
    \includegraphics[width=\textwidth]{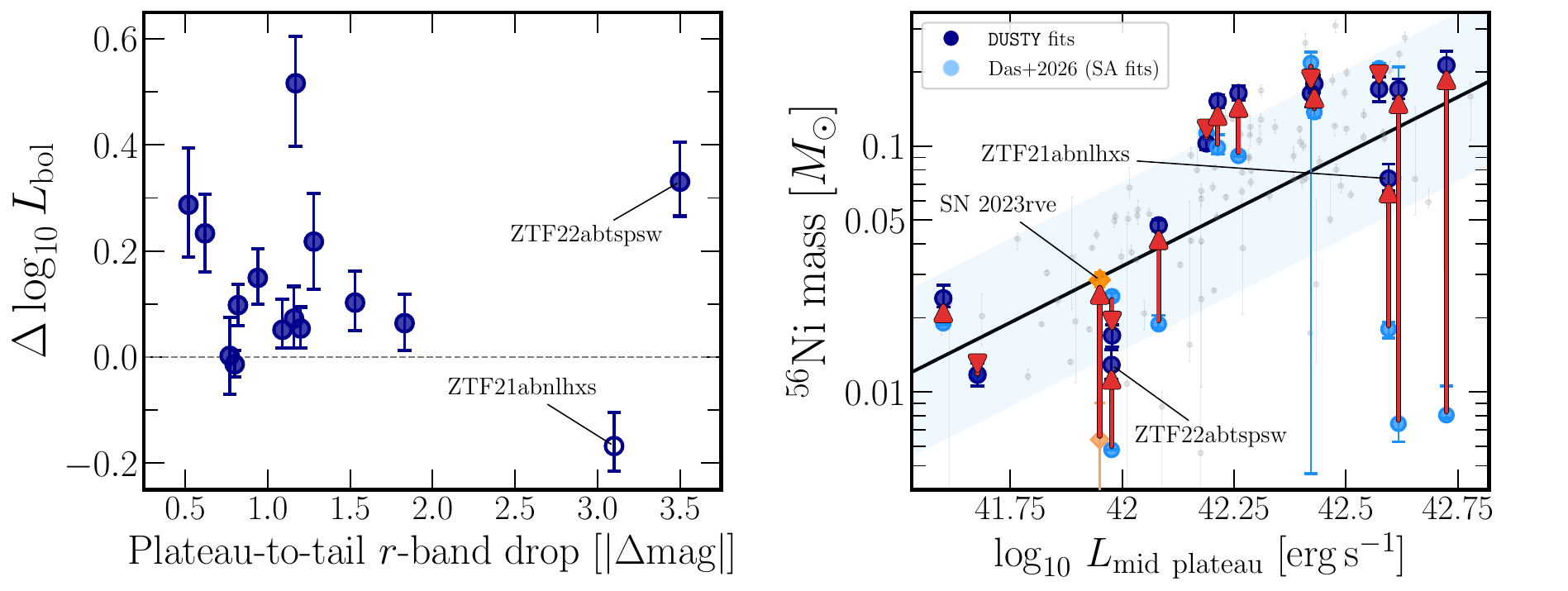}
    \caption{\textit{Left:}  Logarithmic offset between late-time bolometric luminosity estimates including \ac{MIR} data and optical-only ($\Delta \log_{10} L_\text{bol}=\log_{10} L_\text{bol, opt+MIR}- \log_{10} L_\text{bol, opt}$) as a function of the $r$-band magnitude drop ($|\Delta m_r|$) at the plateau-to-tail transition for our sample of 15 Type IIP \acp{SN}. \textit{Right:} $^{56}$Ni mass as a function of mid-plateau bolometric luminosity for 14 Type IIP \acp{SN} from our sample compared to the full sample from \citet{Das:2026a} (gray points). Light blue circles mark the $^{56}$Ni masses from \citet{Das:2026a} using semi-analytical light curve fits \citep{Nagy:2016}. Dark blue circles show corrected $^{56}$Ni masses derived from our \DUSTY~radiative transfer fits to the optical+\ac{MIR} \acp{SED}. Red arrows connect the semi-analytical estimates to our tail-based optical+\ac{MIR} estimates; shifts reflect both the \ac{MIR} contribution and the difference in method for estimating $^{56}$Ni mass. We show SN 2023rve (orange diamond) with its optical-only $^{56}$Ni mass estimate and approximate mid-plateau luminosity from \citet{Rosowsky:2026}, along with the corrected $^{56}$Ni mass from this work. The solid black line and shaded region show a linear fit and $\pm1\hat{\sigma}$ scatter to $\log {M_{^{56}\text{Ni}}}$ vs. $\log L_\text{mid-plateau}$ for the full sample ($N=120$).}
    \label{fig:Lbolcorrections}
\end{figure*}

The late-time optical-to-\ac{MIR} \acp{SED} of our sample are shown in Figure~\ref{fig:SEDs} along with the resulting fits of the \DUSTY\ model. The figure shows the \ac{MAP} model fits for both shell thicknesses and reports the corresponding $T_\text{d}$, $\tau$, and $\log_{10} L$ values for $R_2/R_1=2$, along with showing 150 random posterior draws for both model thicknesses. The corresponding fit parameters and their uncertainties are listed in Table~\ref{table:dustyfits} in Appendix~\ref{app:DUSTYfits}. In the majority of the objects, $W1$ and $W2$ fluxes lie above the Rayleigh-Jeans tail of the Nugent Type IIP \ac{SN} spectral template reflecting the presence of a dust excess. The excess is corroborated by the recovered optical depths from model fitting, with 7/15 objects exceeding unity ($\tau>1$) at $>3\sigma$ significance and 9/15 at $>2\sigma$; the most dramatic individual objects with high optical depths are ZTF18abjndhh, ZTF19aarykkb, and ZTF22abtspsw. We further analyze 6 additional objects from the \citet{Das:2026a} sample with WISE non-detections as upper limits, deriving an upper limit on optical depth. Though the optical depth is ultimately not constrained, these objects are shown in Figure~$\ref{fig:Lbol_analysis}$ in Appendix~\ref{app:Lbol_analysis}. The models involving the two thicknesses do not exhibit dramatic differences. The recovered luminosities differ by $\leq 0.02$ dex in $\log_{10} L$ ($\leq5\%$ in $L$); we adopt this difference as a systematic uncertainty on $\log_{10} L$. We also present the late-time optical-to-\ac{MIR} \acp{SED} of the two archival candidates for fallback \acp{SN} (\ac{SN}\,2023rve and \ac{SN}\,2015C) in Figure \ref{fig:SEDs_adhoc}.


Inclusion of the MIR flux generally increases the inferred late-time bolometric luminosity ($L_\text{bol}$) compared to estimates from fitting spectral templates to optical data alone (Appendix \ref{app:Lbol_analysis}). Figure~\ref{fig:Lbolcorrections} presents the logarithmic offset between the estimates as a function of the $r$-band magnitude drop at the plateau-to-tail transition. A large plateau-to-tail drop has been commonly used to identify signatures of fallback as relatively luminous SNe with faint radioactive emission \citep{Das:2026a}. Across the sample, the \ac{MIR} contribution increases $L_\text{bol}$ by a mean of $0.13$ dex (median $0.10$ dex) corresponding to a factor of $\sim 1.3\times$ with offsets up to $0.52$ dex (ZTF18abjndhh). The correction tends to be larger for objects with steeper plateau-to-tail transitions: ZTF22abtspsw, which exhibits the largest plateau-to-tail drop in the \citet{Das:2026a} ZTF sample, shows one of the larger corrections ($\Delta \log_{10}L_\text{bol}\sim 0.33$ dex). One outlier object, ZTF21abnlhxs, with the second largest plateau-to-tail drop, shows a negative offset. We attribute this to the \ac{SED} being potentially contaminated by the rapidly fading (between optical and WISE observations) recombination flux at the very end of the plateau (Figure \ref{fig:lightcurves}). The model fits for the two archival objects also have recovered optical depths exceeding unity, particularly supported by the $W2$ flux excess observed in \ac{SN}\,2015C (Figure \ref{fig:SEDs_adhoc}).


\section{Discussion} \label{sec:discussion}

Our modeling including the late-time \ac{IR} data indicates that addition of the \ac{IR} luminosity produces significant corrections to the inferred $^{56}$Ni masses, motivating a systematic investigation of the fallback candidates, as well as the landscape of the larger sample. 


\subsection{Dust-corrected $^{56}$Ni masses and the $M_{\rm ^{56}Ni}$--$\log{L_\text{mid-plateau}}$ relation}
\label{sec:disc-1}

Compared to the $^{56}$Ni mass estimates based on semi-analytical light curve-fitting in \citet{Das:2026a}, including the \ac{MIR} flux increases the mass in 9 of the 14 objects (median increase is $1.42 \times$). We examine these corrections in the phase space of the strong correlation between the $^{56}$Ni mass ($M_{\rm ^{56}Ni}$) and mid-plateau luminosity ($\log{L_\text{mid-plateau}}$) in core-collapse SNe \citep{Das:2026a}\footnote{Other studies find a strong correlation between peak or plateau-phase luminosity and $^{56}$Ni mass expressed using absolute V-band magnitude at 50 days post-explosion ($M_V^{50d}$, \citealp{Hamuy:2003}, \citealp{Spiro:2014}, \citealp{Rodriguez:2021}).}, as shown in Figure~\ref{fig:Lbolcorrections}. The implied corrections to $M_{\rm ^{56}Ni}$ when including \ac{IR} data correct all the low-yield outliers that are covered in our sample, making them consistent with the broader observed correlation. The largest corrections appear in the lowest-$M_{\rm ^{56}Ni}$ outliers in the $M_{\rm ^{56}Ni}$--$\log{L_\text{mid-plateau}}$ plane, suggesting that while the broader correlation holds, \ac{IR} data is necessary to recover $^{56}$Ni masses for events that form dust at late phases. Compared to the $^{56}$Ni mass estimate for SN\,2023rve based on optical data \citep{Rosowsky:2026}, including the \ac{IR} emission increases the estimated $^{56}$Ni yield by $\approx 4.5\times$.\footnote{Although SN\,2015C has a late-time optical spectrum, its optical photometric evolution was not measured at late phases, precluding a direct comparison of the $^{56}$Ni mass estimate.}~Our conclusions mirror those of SN\,2007od, where inclusion of \ac{IR} data corrected the anomalously low $^{56}$Ni mass \citep{Rodriguez:2021}.

We note that the magnitude of the correction in Figure \ref{fig:Lbolcorrections} depends on the original light-curve fits of \citet{Das:2026a} using the semi-analytical models of \citet{Nagy:2016}. The \citet{Nagy:2016} models fit $M_{\rm ^{56}Ni}$ and a gamma-ray trapping efficiency parameter ($A_g$) to a two-component (core + envelope) structure assuming power-law ejecta density profiles, following the analytics of \citet{Arnett:1989}, \citet{Popov:1993}, \citet{Blinnikov:1993}, and \citet{Nagy:2014}. \citet{Nagy:2016} calibrate the opacities of each component using synthetic light curves computed with the hydrodynamic code SNEC \citep{Morozova:2015}. These fixed opacity values do not solve the persisting correlations between remaining parameters, e.g., explosion energy, progenitor radius, and ejecta mass, as noted in Section 8 of \citet{Nagy:2016}. Light curves primarily constrain combinations of these quantities rather than their individual values,\footnote{Type IIP light-curve models are non-unique given realistic variance in pre-\ac{SN} envelope masses and radii \citep[e.g.,][]{Dessart:2019,Goldberg:2019,Goldberg:2020,Martinez:2019,Fang:2025a,Fang:2025b,Fang:2025c,Fang:2025d}; see \citealt{Hsu:2025,Forde:2025,Fang:2025ixf} for \ac{SN}\,2023ixf specifically.} and are also sensitive to, among other things, the assumed density profile of the stellar ejecta. Conversely, our estimate of $M_{\rm ^{56}Ni}$ is determined from fitting the radioactive decay-tail luminosity directly, and isolated from these plateau parameters ($\kappa$, $M_\text{ej}, E_\text{exp}, R_0$). 

While we cannot exclude the contribution of dust heating from late-time circumstellar material (CSM) interaction in artificially enhancing the inferred $^{56}$Ni yield in some objects, it would be unlikely for the CSM interaction power to precisely match the $M_{\rm ^{56}Ni}$--$\log{L_\text{mid-plateau}}$ correlation in majority of objects. We further investigate the location of dust in Appendix \ref{app:dustorigin} as inferred from our models to constrain its origin, in particular noting that the mid-plateau luminosities of objects with pre-existing circumstellar dust may be overestimated.

Our modeling assumes a spherically symmetric dust distribution, which may not be strictly true for newly formed dust in the inner SN ejecta. As objects with dust formed away from our line of sight should not exhibit optical attenuation, the primary uncertainty arises then in cases where we infer significant optical attenuation (high $\tau$, and high correction to $^{56}$Ni mass) possibly due to dust formation along our line of sight. In such cases, the inferred dust luminosity is a lower limit as the dust is only heated by intercepted light over the solid angle it subtends at the heating source, thereby further strengthening our corrections. Even so, for a highly flattened disk or torus distribution with equatorial optical depth as high as $\tau_\text{e}\sim1000$, the luminosity observed by an equatorial observer assuming isotropic emission is reduced only modestly ($\approx2$--$5\times$) depending on the optical depth of the poles \citep{Kochanek:2024}. The reduction to inferred luminosity is modest because optical photons scatter off dust above the disk towards the equator. If our line-of-sight is along the equatorial plane, our inferred bolometric luminosities would thus represent lower limits, and therefore move the sources still higher in inferred $^{56}$Ni mass, and away from the fallback region.

\subsection{Investigation of proposed partial fallback candidates}
\label{sec:disc-2}

\citet{Das:2026a} identify five possible candidates for fallback SNe in their sample based on the steep drop from plateau to the radioactive tail (and the implied low $^{56}$Ni mass). Two of these objects are included in our sample (ZTF21abnlhxs and ZTF22abtspsw) and are highlighted in Figure~\ref{fig:Lbolcorrections}. While \citet{Das:2026a} also suggested these sources as possible electron-capture \ac{SN} candidates \citep{Nomoto1984}, their generally high $^{56}$Ni mass ($\gtrsim 0.01$\,\Msun) and explosion energy  ($\gtrsim 10^{51}$\,erg) from light-curve fitting \citep{Das:2026a} are inconsistent with theoretical predictions \citep{Kitaura:2006,Wanajo:2009,Tominaga2013, Radice:2017}. The \ac{SED} epoch of ZTF21abnlhxs is not robustly in the tail (Figure \ref{fig:lightcurves}), nonetheless the late-time \ac{SED} of ZTF22abtspsw is consistent with dust formation producing the steep optical drop in the light curve. The resulting correction in the bolometric luminosity makes it further consistent with the overall $M_{\rm ^{56}Ni}$--$\log{L_\text{mid-plateau}}$ correlation.\footnote{We note that asymmetric $^{56}$Ni distributions and $^{56}$Ni mixing efficiency can also shape \ac{SN} light curves \citep[see, e.g.,][]{Duffell:2016,Paxton:2019,Kozyreva:2019,Utrobin:2017,Utrobin:2019, 2025ApJ...982....9V,Sarin:2026}. In particular, suppressed mixing can specifically produce an unusually steep decline \citep{Karri:2026}.}

Two additional fallback candidates in the literature (\ac{SN}\,2023rve and \ac{SN}\,2015C; \citealt{Rosowsky:2026}) have NEOWISE coverage at late phases --- both flagged due to their anomalously low nebular-phase [O I] emission. Our analysis of the late-time \ac{SED} indicates presence of dust formation in both objects ($\tau \gtrsim 1.5$), particularly independently confirmed by the $W2$ excess in SN\,2015C (Figure \ref{fig:SEDs_adhoc}) and a large bolometric flux correction ($\approx 4\times$) for the case of SN\,2023rve. \citet{Rosowsky:2026} propose dust formation in \ac{SN} ejecta as an alternative explanation for suppressed [O I] emission, building on \citet{Dessart:2025}, whose models show that [O I] emission is preferentially hidden by dust formed in the inner ejecta. Therefore, we exclude evidence for fallback in all the reported candidates from the literature that have late-time detections in NEOWISE data. 

\subsection{Comparison to theoretical explosion models}
\label{sec:disc-3}

\begin{figure}
\includegraphics[width=\columnwidth]{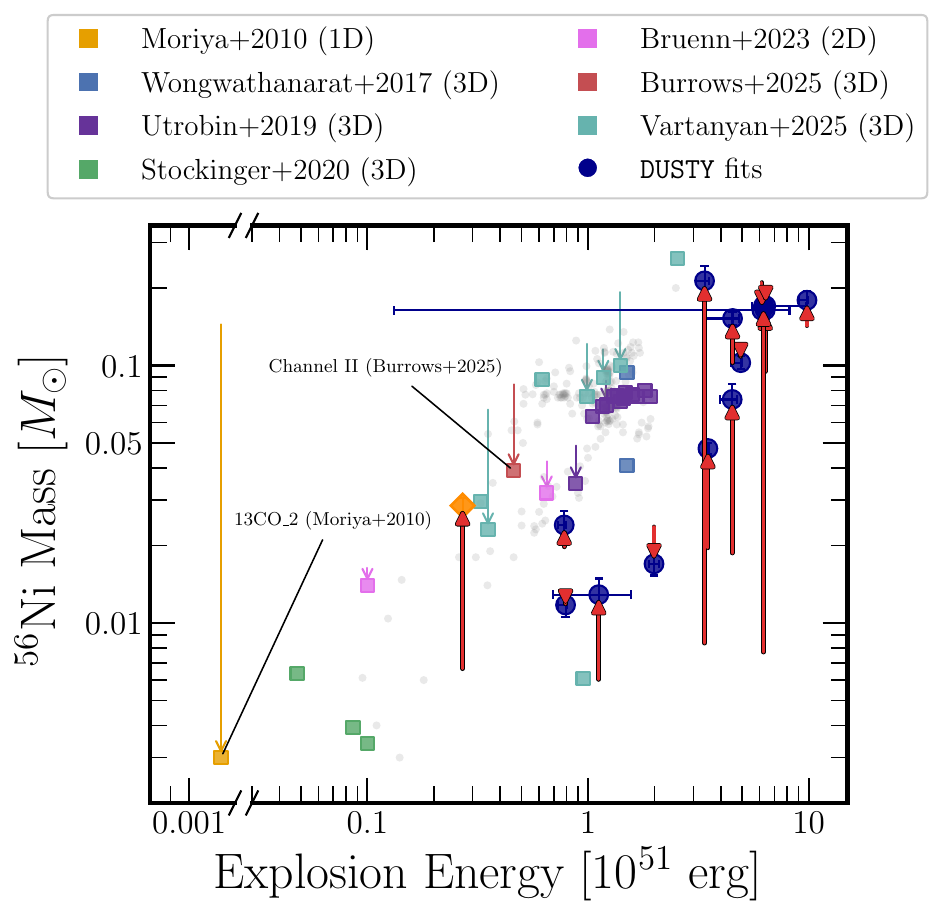}
    \caption{\textsuperscript{56}Ni mass as a function of explosion energy for 14 Type IIP \acp{SN} from our sample (dark blue circles) and archival candidate SN\,2023rve (orange diamond), compared to theoretical core-collapse \ac{SN} simulations that quantify a non-zero amount of  \textsuperscript{56}Ni fallback: \citet{Moriya:2010} (gold square), \citet{Wongwathanarat:2017} (blue squares), \citet{Utrobin:2019} (purple squares), \citet{Stockinger:2020} (green squares), \citet{Bruenn:2023} (pink squares), \citet{Burrows:2025} (red square), and \citet{Vartanyan:2025,2025ApJ...982....9V,Burrows:2025} (teal squares). Grey points show models without \textsuperscript{56}Ni fallback for comparison. Our measured \textsuperscript{56}Ni masses follow the same formatting as Figure~\ref{fig:Lbolcorrections}, with semi-analytical explosion-energy estimates from \citet{Das:2026a}.
    Thin downward arrows on the theoretical models represent the reported estimates of fallback \textsuperscript{56}Ni accretion onto the compact remnant in simulations with significant fallback ($>15\%$). We highlight and annotate two scenarios: i) the $13$ \Msun~progenitor model for \ac{SN}\,2008ha from \citet{Moriya:2010} which experiences the largest fraction of fallback and ii) the $23$ \Msun~progenitor model from \citet{Burrows:2025} which produces a SN explosion but experiences late-time fallback accretion that turns the initial $\approx 1.72$\Msun~neutron star remnant 
    into a $\approx 4.9$ \Msun~\ac{BH} \citep{2025ApJ...982....9V}.}
    \label{fig:theory}
\end{figure}

In partial fallback events, the innermost ejecta --- mainly products of explosive nucleosynthesis --- fall back and are accreted by the remnant, reducing the ejected $^{56}$Ni yield relative to the total synthesized material \citep{Fryer:1999, Kochanek:2008}. Although the landscape of theoretical predictions is sparse and model-dependent, some simulations find significant fallback in models of \ac{BH} formation that explode as \acp{SN}: \citet{Burrows:2025, Vartanyan:2025} report $\sim 56\%$ of $0.088 $ \Msun~synthesized $^{56}\text{Ni}$ accreted ($44\%$ ejected) for a $23$ \Msun~progenitor, driving the collapse of a $1.7$~\Msun\ neutron star remnant into a $\sim 4.9$ \Msun~\ac{BH}; \citet{Utrobin:2019} find final $^{56}$Ni mass yields are $\sim 68-77\%$ ($\sim 23-32\%$ accreted) of the initial synthesized $^{56}\text{Ni}$ across their W16-1 and W18x-1 models; \citet{Bruenn:2023} find $16$--$18\%$ accretion depending on explosion energy; and \citet{Moriya:2010} find in their fallback \ac{SN} model $\approx 98\%$ $^{56}$Ni fallback.

To compare the $^{56}$Ni yields from our work, we plot $M_{\rm ^{56}Ni}$ against $E_\text{exp}$ (derived from the fits of \citealt{Das:2026a}) in Figure~\ref{fig:theory} alongside a suite of models that predict and quantify $^{56}$Ni fallback in core-collapse simulations \citep{Moriya:2010, Wongwathanarat:2017, Utrobin:2019, Stockinger:2020, Bruenn:2023, Burrows:2025, Vartanyan:2025, 2025ApJ...982....9V}. Fallback lowers the ejected $^{56}$Ni mass relative to the total synthesized yield, and these models predict deficits of up to $\gtrsim 50\times$ \citep{Moriya:2010} over a range of explosion energies that overlaps with our sample. Figure~\ref{fig:theory} particularly highlights models that predict $>15\%$ fallback \citep{Moriya:2010, Utrobin:2019, Bruenn:2023, Burrows:2025, Vartanyan:2025, 2025ApJ...982....9V}.

As noted in \citet{Das:2026a}, Figure \ref{fig:theory} also shows that the semi-analytical fits employing the models of \citet{Nagy:2016} produce larger explosion energies compared to theoretical models. These models are subject to uncertainties arising from opacity assumptions, assumed density profiles, and correlations among fit parameters. Accounting for the IR excess in $^{56}$Ni mass estimates generally brings the sources in better agreement with the yields predicted in the models, while preserving the known correlation between explosion energy and $^{56}$Ni mass. Although some older models \citep[e.g.,][]{Moriya:2010} predict severe fallback (and low explosion energies) which are disfavored by our sample, more recent simulations \cite{Vartanyan:2025, 2025ApJ...982....9V} predict lower amounts of $^{56}$Ni deficit, and are therefore not particularly well-constrained by our results. Continued theoretical explorations of fallback scenarios are necessary to quantify whether large amounts of $^{56}$Ni fallback can be produced in the case of normal explosion energies around $\sim 10^{51}$\,erg.

\begin{figure*}
    \centering    
    \includegraphics[width=.8\textwidth]{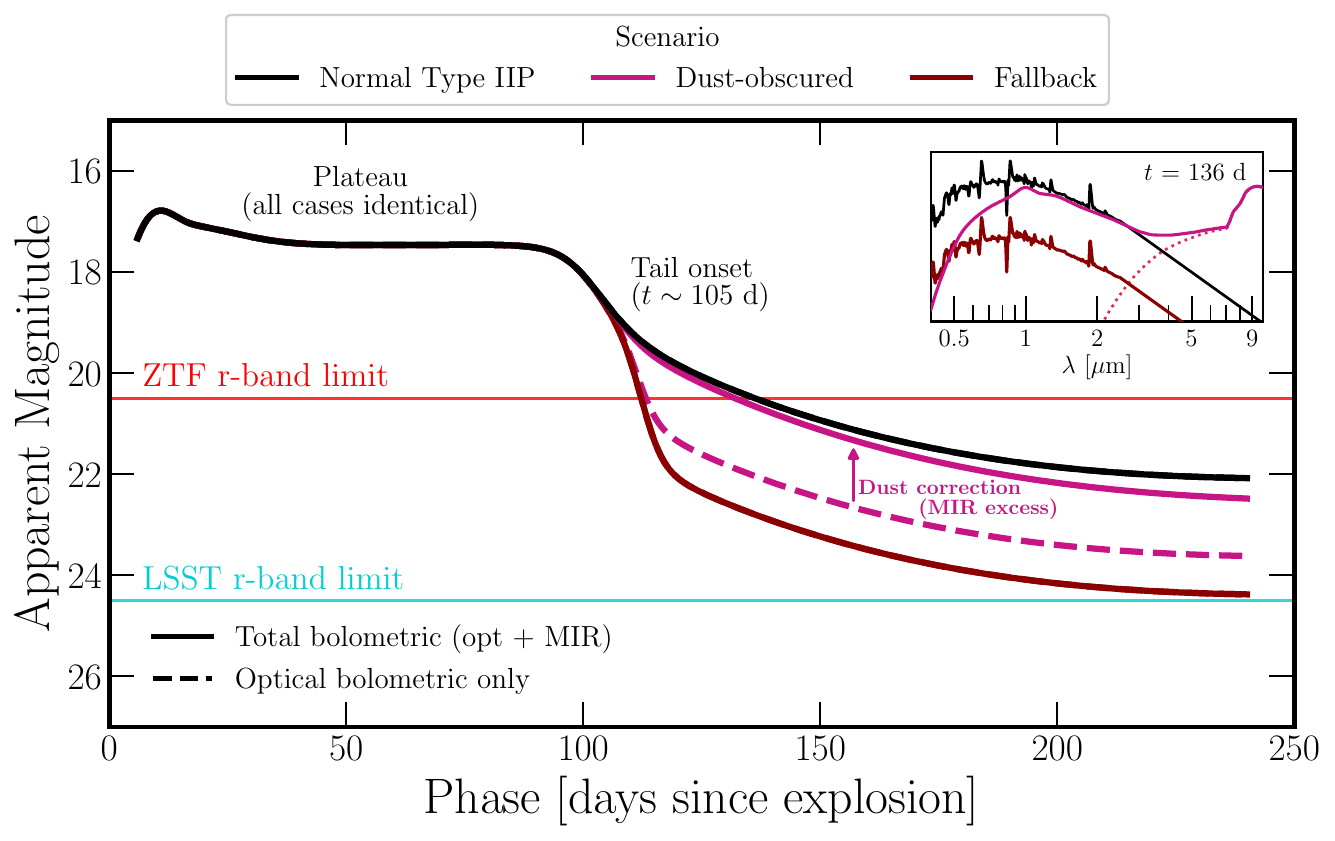}
    \caption{Schematic Type IIP light curves for the normal (black), dust-obscured (magenta), and partial-fallback (copper) cases. The plateau phase is identical across all three scenarios. In the radioactively-powered tail phase the light curve diverges: a normal Type IIP results in a typical $^{56}$Co-powered tail, a dust-obscured case in which newly formed dust attenuates and reprocesses optical emission into the \ac{MIR}, and a fallback case with reduced ejected $^{56}$Ni and luminosity. Solid lines show the total bolometric luminosity (optical + \ac{MIR}), while dashed lines show the optical contribution alone; the dust correction is annotated. Horizontal lines mark the detection limits for \ac{ZTF} ($r$-band) and \ac{LSST} ($r$-band), illustrating how tail-phase emission of promising fallback candidates is undetectable with current surveys but within reach of \ac{LSST}. \textit{Inset:} Tail phase \acp{SED} for the three cases, with the \DUSTY\ thermal dust emission component (dotted). The dust-obscured and fallback cases diverge at $\geq 2\ \mu \text{m}$.}
    \label{fig:LSST}
\end{figure*}

\subsection{Identification in the LSST era}
\label{sec:disc-4}

Our results highlight important caveats for identification of fallback SN candidates via late radioactive emission in the era of the \ac{LSST} survey, which will provide exquisitely deep late-time photometric coverage of SNe. While the \ac{ZTF} sample of \citet{Das:2026a} has a sizable sample of late-time photometry measurements, identification of the most promising fallback events (e.g., with no $^{56}$Ni emission; \citealt{Antoni2025}) critically relies on deep late-time coverage. To demonstrate this potential, Figure~\ref{fig:LSST} illustrates the identification strategy using late-time coverage on the radioactive tail ($\gtrsim 100\,\text{d}$) for three scenarios: normal, dust-forming, and fallback Type IIP \acp{SN}. Although the sensitivity of current surveys (e.g., \ac{ZTF}) poses a challenge to characterizing the faint tail behavior --- particularly for dust-obscured and fallback candidates --- \ac{LSST} will extend the depth of current optical surveys by $\gtrsim 40\times$ in flux, thereby extending the survey volume by $\gtrsim 250\times$. 

Despite this potential, our analysis of the \ac{ZTF} sample and Figure~\ref{fig:LSST} shows that both dust-obscured and fallback core-collapse \acp{SN} scenarios can produce similar optical appearance during the faint radioactive tail. The inset \acp{SED} demonstrate that the two scenarios only diverge at wavelengths greater than $\sim 2 \ \mu\text{m}$ where the dust emission becomes apparent. Therefore, \ac{IR} observations at late phases are necessary to break this degeneracy by recovering luminosity reprocessed to longer wavelengths. Such observations would require a flexible network of \ac{IR} follow-up telescopes capable of promptly obtaining late-time \ac{IR} light curves for large numbers of \ac{LSST} discoveries (e.g., \citealt{Dong2026,Ibrahim2026}) in order to jointly model the reddened optical \ac{SED} and thermal dust excess and identify effects of circumstellar dust formation. Furthermore, while the analysis presented in this work relied on serendipitous NEOWISE observations, systematic \ac{IR} follow-up will also enable demographic studies to constrain the fraction of core-collapse \acp{SN} that exhibit fallback and may be forming \acp{BH}. 


\section{Summary} \label{sec:conclusion}

We present a systematic study of late-time \ac{MIR} emission during the radioactive tail phase of 15 Type IIP \acp{SN} from the \ac{ZTF} volume-limited survey \citep{De2020, Das:2026a} together with additional candidates from the literature with peculiar late-time behavior. Using \DUSTY~radiative-transfer modeling, we test whether previously identified fallback candidates with anomalously low $^{56}$Ni masses can be explained by dust reprocessing. We summarize our key results here:
\begin{itemize}

    \item \textbf{By fitting late-time \acp{SED} with \DUSTY, we confirm evidence of dust reprocessing in our sample.} For the majority of \acp{SN} in our sample, we find \ac{MIR} excess, further validated by recovered optical depths from model fitting that typically exceed unity for 9/15 objects in the \ac{ZTF} sample.

    \item \textbf{Including \ac{MIR} flux in the bolometric late-time luminosity leads to significant corrections to $^{56}$Ni mass across our sample.} We find a median increase of $\sim 1.4 \times$ in $^{56}$Ni masses when adding \ac{IR} luminosity compared to bolometric late-time luminosity measured from optical data alone.

    \item \textbf{The most promising proposed fallback candidates show evidence of dust in our \ac{IR} analysis, suggesting that dust formation explains their peculiar late-time behavior.} Our modeling of the three fallback candidates --- ZTF22abtspsw, \ac{SN}\,2023rve, and \ac{SN}\,2015C --- reveals dust optical depths $\tau\gtrsim 1$--$2$ and substantial upward revisions to their inferred $^{56}$Ni yields, removing the need to invoke fallback to explain their faint late optical luminosity or weak [O I] emission.

    \item \textbf{Comparison of our results to existing theoretical models that predict $^{56}$Ni fallback disfavors the most extreme fallback scenarios.} While more recent simulations of BH formation do not predict very large amounts of $^{56}$Ni fallback, future work on a wider variety of explosion scenarios is necessary to characterize fallback at typical explosion energies of $\sim 10^{51}$\,erg.

    \item \textbf{\ac{LSST} will enable greater searches for partial fallback events but we need systematic late-time \ac{IR} follow-up.} \ac{IR} coverage is necessary to confirm genuine anomalously low luminosity radioactive tails and $^{56}$Ni masses and rule out dust reprocessing which may produce the same observational signatures predicted for fallback.
    
\end{itemize}



\section{Software and third party data repository citations} \label{sec:cite}
This work made use of the following software packages: \texttt{astropy} \citep{astropy:2013,astropy:2018,astropy:2022,astropy_21262391}, \texttt{Jupyter} \citep{2007CSE.....9c..21P,kluyver2016jupyter}, \texttt{matplotlib} \citep{Hunter:2007}, \texttt{numpy} \citep{numpy}, \texttt{pandas} \citep{mckinney-proc-scipy-2010,pandas_21500199}, \texttt{python} \citep{python}, \texttt{scipy} \citep{2020SciPy-NMeth,scipy_20764140}, \texttt{astroquery} \citep{2019AJ....157...98G,astroquery_17163526}, \texttt{corner.py} \citep{corner-Foreman-Mackey-2016,corner.py_21208839}, \texttt{Cython} \citep{cython:2011}, \texttt{emcee} \citep{emcee-Foreman-Mackey-2013,emcee_10996751}, \texttt{DUSTY} \citep{Ivezic:1997}, and \texttt{h5py} \citep{collette_python_hdf5_2014,h5py_7560547}. The authors also acknowledge the use of Claude (Anthropic; Sonnet 5) to perform data visualization and table edits.

This research has made use of the Astrophysics Data System, funded by NASA under Cooperative Agreement 80NSSC21M00561. This research also made use of the dust extinction models provided by \texttt{dust\_extinction} \citep{Gordon+2024:2024JOSS....9.7023G, dust_extinction_18510679}.

Software citation information aggregated using \texttt{\href{https://www.tomwagg.com/software-citation-station/}{The Software Citation Station}} \citep{software-citation-station-paper,software-citation-station-zenodo}.
\begin{acknowledgments}
We thank the anonymous referee for a careful review of our manuscript and providing valuable feedback to improve its contents. The authors thank Anirudh Patel, Andrea Antoni, Brian Metzger, Greg Bryan, and Max Isi for useful discussions and valuable feedback. We acknowledge the support of the National Aeronautics and Space Administration through ADAP grant number 80NSSC24K0663, and the Mt Cuba Astronomical Foundation for support of the instrumentation designs. The computations reported in this paper were (in part) performed using resources made available by the Flatiron Institute. The Flatiron Institute is supported by the Simons Foundation. VK and JAG are supported by NASA through the NASA Hubble Fellowship grant \#HST-
HF2-51578.001-A awarded by the Space Telescope Science Institute, which is operated
by the Association of Universities for Research in Astronomy, Inc., for NASA, under
contract NAS5-26555. 
MF acknowledges support from the Natural Sciences and Engineering Research Council of Canada under grant RGPIN-2023-05511. 
\end{acknowledgments}





%
\facilities{Zwicky Transient Facility (ZTF), NEOWISE, ATLAS}





\appendix
\label{app}
\section{Parity-baseline subtraction for WISE observations}
\label{app:paritybaselinesubtraction}

\begin{figure*}[h!]
    \centering  
    \includegraphics[width=.8\textwidth]{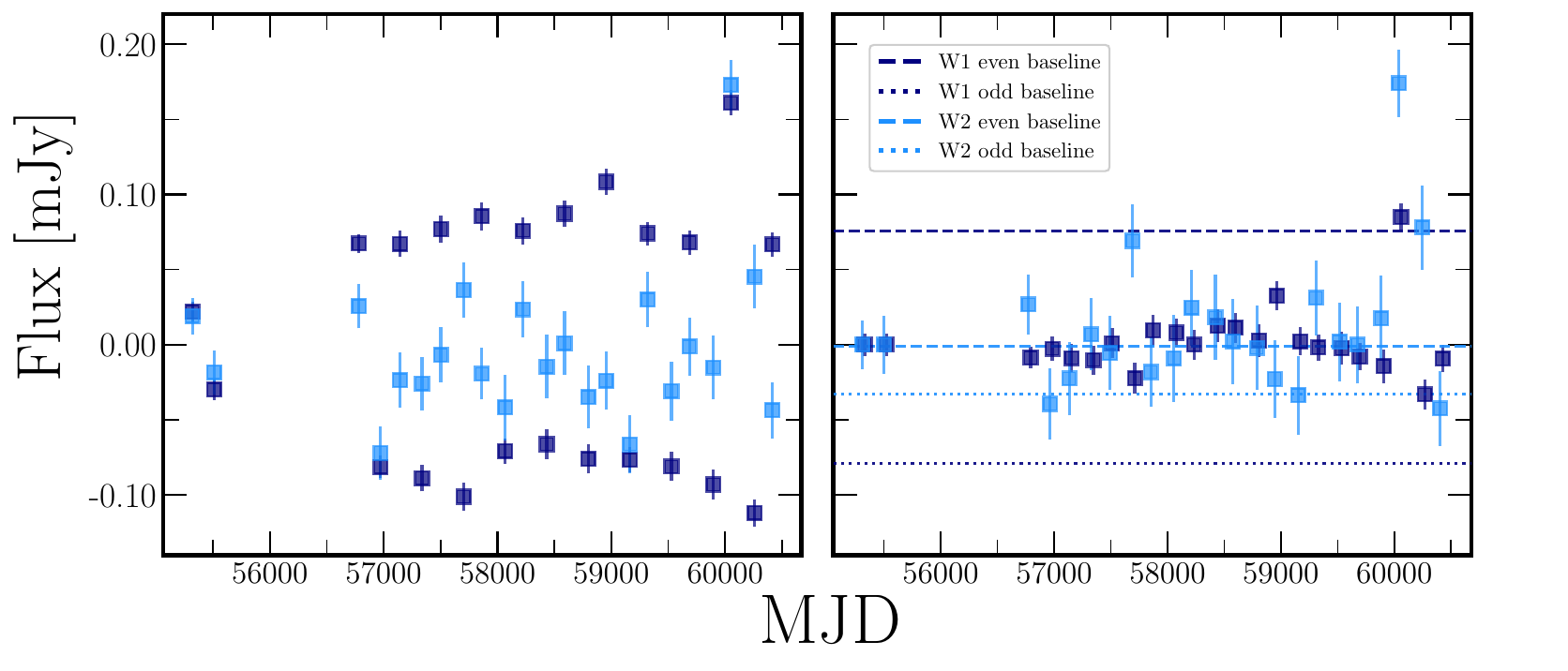}
    \caption{Parity-baseline subtraction applied to WISE photometry for the object ZTF22abtspsw. \textit{Left:} Raw WISE $W1$ (dark blue) and $W2$ (light blue) flux densities, showing alternating even/odd epoch offsets. \textit{Right:} The same WISE flux densities after parity-baseline subtraction, with the even (dashed) and odd (dotted) baselines overlaid. Residual flux in the pre-explosion window is consistent with zero and the late-time excess at MJD $\gtrsim 60000$ is the \ac{SN} contribution.}
    \label{fig:wise_lc}
\end{figure*}

WISE photometry of SNe on complex host-galaxy backgrounds is affected by the scan-orientation dependent \ac{PSF} of the instrument, producing alternating flux offsets between even- and odd-indexed epochs. To correct this, we implement a bias correction on $W1$ and $W2$ flux data by deriving a scan orientation-dependent baseline for observations taken $>200$ days before the \ac{SN}, independently for the original WISE (MJD $<56650$) and NEOWISE mission phases, and subtract the corresponding baselines in data taken post-SN. We rescale the photometric uncertainties by $\sqrt{\chi^2_\text{red}}$ of the background residuals, to account for underestimated additional noise sources, and by the robust RMS of the background S/N distribution $(P_{84}-P_{16})/2$, to correct for non-Gaussianity. An example of the correction procedure is shown in Figure~\ref{fig:wise_lc}. 

\section{\DUSTY\ fits}
\label{app:DUSTYfits}
Table \ref{table:dustyfits} lists the posterior estimates of dust properties and updated $^{56}$Ni masses from \DUSTY~fits. Results are generally insensitive to assumed shell thickness: $L$ and $M_{^{56}\rm Ni}$ differ $\lesssim 5 \%$ between $R_2/R_1=2$ and $5$.
\begin{table*}[htbp]
\centering
\caption{Posterior dust properties from \DUSTY~radiative transfer fits \citep{Ivezic:1997} using the time-evolving Nugent Type IIP template \citep{Baron:2004}, matched to each object's SED phase, as the input spectrum. Reported are maximum a posteriori (MAP) values and 16th-84th percentile intervals for dust temperature ($T_\text{dust}$), optical depth ($\tau$), and luminosity ($\log_\text{10}L$), at two shell thicknesses ($R_2/R_1=2.0, 5.0$). Also reported are the $^{56}$Ni masses ($M_{^{56}\text{Ni}}$, in units of $10^{-2}\,M_\odot$) inferred from $\log_{10}L$ using Equation \ref{eq:nimass} \citep{Goldberg:2019}}
\begin{tabular}{l l  c c c c c  c}
\hline
\hline
ZTF Name & IAU Name & Phase [d] & $R_2/R_1$ & $T_{\rm dust}$ [K] & $\tau$ & $\log_{10} L$ [$L_\odot$] & $M_{\rm ^{56}Ni}$ [$10^{-2}\,M_\odot$] \\
\hline
\multirow{2}{*}{ZTF18abjndhh} & \multirow{2}{*}{SN 2018ecj} & \multirow{2}{*}{112} & 2.0 & $426.4^{+108.9}_{-52.8}$ & $3.73^{+0.34}_{-0.57}$ & $8.26^{+0.06}_{-0.12}$ & $13.21^{+2.02}_{-3.15}$ \\
 &  &  & 5.0 & $454.5^{+153.3}_{-67.5}$ & $4.25^{+0.41}_{-0.73}$ & $8.26^{+0.07}_{-0.13}$ & $13.24^{+2.37}_{-3.53}$ \\
\hline
\multirow{2}{*}{ZTF19aadnxnl} & \multirow{2}{*}{SN 2019va} & \multirow{2}{*}{133} & 2.0 & $650.0^{+304.6}_{-162.0}$ & $0.73^{+0.43}_{-0.40}$ & $8.07^{+0.03}_{-0.02}$ & $10.26^{+0.61}_{-0.56}$ \\
 &  &  & 5.0 & $700.0^{+403.7}_{-210.1}$ & $0.82^{+0.54}_{-0.46}$ & $8.07^{+0.03}_{-0.02}$ & $10.32^{+0.62}_{-0.56}$ \\
\hline
\multirow{2}{*}{ZTF19aarykkb} & \multirow{2}{*}{SN 2019dzk} & \multirow{2}{*}{120} & 2.0 & $550.1^{+87.6}_{-65.8}$ & $2.79^{+0.31}_{-0.32}$ & $8.44^{+0.06}_{-0.07}$ & $21.32^{+3.02}_{-3.01}$ \\
 &  &  & 5.0 & $600.1^{+94.3}_{-74.5}$ & $3.18^{+0.33}_{-0.36}$ & $8.43^{+0.06}_{-0.06}$ & $21.09^{+3.01}_{-2.79}$ \\
\hline
\multirow{2}{*}{ZTF19acbwejj} & \multirow{2}{*}{SN 2019upq} & \multirow{2}{*}{286} & 2.0 & $1549.9^{+221.5}_{-212.6}$ & $2.04^{+0.22}_{-0.18}$ & $7.68^{+0.03}_{-0.03}$ & $16.43^{+1.18}_{-1.03}$ \\
 &  &  & 5.0 & $1700.8^{+205.5}_{-233.4}$ & $2.40^{+0.20}_{-0.19}$ & $7.69^{+0.02}_{-0.03}$ & $16.74^{+0.97}_{-0.94}$ \\
\hline
\multirow{2}{*}{ZTF19aclobbu} & \multirow{2}{*}{SN 2019twk} & \multirow{2}{*}{286} & 2.0 & $800.2^{+132.6}_{-106.3}$ & $2.51^{+0.43}_{-0.37}$ & $7.68^{+0.06}_{-0.05}$ & $16.38^{+2.48}_{-1.88}$ \\
 &  &  & 5.0 & $850.0^{+180.7}_{-131.2}$ & $3.01^{+0.51}_{-0.45}$ & $7.69^{+0.06}_{-0.05}$ & $16.95^{+2.52}_{-1.93}$ \\
\hline
\multirow{2}{*}{ZTF21abnlhxs} & \multirow{2}{*}{SN 2021tyw} & \multirow{2}{*}{124} & 2.0 & $116.1^{+785.3}_{-222.4}$ & $1.20^{+0.92}_{-1.08}$ & $7.96^{+0.06}_{-0.05}$ & $7.38^{+1.06}_{-0.79}$ \\
 &  &  & 5.0 & $88.6^{+761.5}_{-244.6}$ & $1.35^{+1.23}_{-1.23}$ & $7.96^{+0.06}_{-0.05}$ & $7.26^{+1.06}_{-0.74}$ \\
\hline
\multirow{2}{*}{ZTF21abnudtb} & \multirow{2}{*}{SN 2021txr} & \multirow{2}{*}{128} & 2.0 & $650.0^{+130.1}_{-97.8}$ & $1.69^{+0.45}_{-0.40}$ & $8.31^{+0.04}_{-0.04}$ & $17.03^{+1.71}_{-1.45}$ \\
 &  &  & 5.0 & $699.9^{+165.6}_{-116.0}$ & $1.96^{+0.54}_{-0.48}$ & $8.32^{+0.04}_{-0.04}$ & $17.26^{+1.77}_{-1.50}$ \\
\hline
\multirow{2}{*}{ZTF21abouuat} & \multirow{2}{*}{SN 2021ucg} & \multirow{2}{*}{134} & 2.0 & $650.0^{+147.8}_{-106.0}$ & $1.13^{+0.31}_{-0.30}$ & $8.31^{+0.04}_{-0.03}$ & $17.93^{+1.52}_{-1.36}$ \\
 &  &  & 5.0 & $700.2^{+202.3}_{-132.4}$ & $1.28^{+0.38}_{-0.37}$ & $8.31^{+0.04}_{-0.03}$ & $18.07^{+1.58}_{-1.39}$ \\
\hline
\multirow{2}{*}{ZTF21acpqqgu} & \multirow{2}{*}{SN 2021aewn} & \multirow{2}{*}{156} & 2.0 & $1350.8^{+525.1}_{-648.4}$ & $0.31^{+0.50}_{-0.25}$ & $7.65^{+0.02}_{-0.02}$ & $4.76^{+0.25}_{-0.25}$ \\
 &  &  & 5.0 & $1551.8^{+525.1}_{-682.5}$ & $0.35^{+0.62}_{-0.29}$ & $7.65^{+0.02}_{-0.02}$ & $4.78^{+0.26}_{-0.25}$ \\
\hline
\multirow{2}{*}{ZTF22aativsd} & \multirow{2}{*}{SN 2022ovb} & \multirow{2}{*}{137} & 2.0 & $621.5^{+106.8}_{-82.8}$ & $1.90^{+0.30}_{-0.31}$ & $8.28^{+0.05}_{-0.05}$ & $17.06^{+2.03}_{-1.83}$ \\
 &  &  & 5.0 & $650.0^{+130.0}_{-96.0}$ & $2.24^{+0.36}_{-0.37}$ & $8.29^{+0.05}_{-0.05}$ & $17.55^{+2.10}_{-1.92}$ \\
\hline
\multirow{2}{*}{ZTF22aaywnyg} & \multirow{2}{*}{SN 2022pru} & \multirow{2}{*}{121} & 2.0 & $549.8^{+434.3}_{-252.0}$ & $1.11^{+0.65}_{-0.33}$ & $7.49^{+0.05}_{-0.04}$ & $2.40^{+0.32}_{-0.19}$ \\
 &  &  & 5.0 & $600.1^{+507.7}_{-298.5}$ & $1.27^{+0.75}_{-0.39}$ & $7.49^{+0.05}_{-0.04}$ & $2.41^{+0.32}_{-0.19}$ \\
\hline
\multirow{2}{*}{ZTF22abnujbv} & \multirow{2}{*}{SN 2022xus} & \multirow{2}{*}{148} & 2.0 & $649.9^{+93.8}_{-72.4}$ & $1.90^{+0.41}_{-0.39}$ & $7.23^{+0.04}_{-0.04}$ & $1.70^{+0.16}_{-0.15}$ \\
 &  &  & 5.0 & $650.0^{+120.8}_{-88.7}$ & $2.38^{+0.53}_{-0.52}$ & $7.25^{+0.04}_{-0.04}$ & $1.78^{+0.17}_{-0.16}$ \\
\hline
\multirow{2}{*}{ZTF22abtspsw} & \multirow{2}{*}{SN 2022aagp} & \multirow{2}{*}{154} & 2.0 & $750.0^{+113.3}_{-90.6}$ & $2.60^{+0.37}_{-0.34}$ & $7.09^{+0.06}_{-0.06}$ & $1.29^{+0.20}_{-0.16}$ \\
 &  &  & 5.0 & $797.6^{+143.6}_{-108.4}$ & $3.10^{+0.42}_{-0.41}$ & $7.10^{+0.06}_{-0.06}$ & $1.33^{+0.20}_{-0.17}$ \\
\hline
\multirow{2}{*}{ZTF23aaxadel} & \multirow{2}{*}{SN 2023pbg} & \multirow{2}{*}{128} & 2.0 & $1099.8^{+226.2}_{-192.5}$ & $1.64^{+0.17}_{-0.16}$ & $8.26^{+0.02}_{-0.02}$ & $15.23^{+0.89}_{-0.85}$ \\
 &  &  & 5.0 & $1249.8^{+262.5}_{-226.8}$ & $1.95^{+0.20}_{-0.19}$ & $8.27^{+0.02}_{-0.03}$ & $15.61^{+0.92}_{-0.88}$ \\
\hline
\multirow{2}{*}{ZTF23abnogui} & \multirow{2}{*}{SN 2023wcr} & \multirow{2}{*}{164} & 2.0 & $700.0^{+134.6}_{-102.7}$ & $1.84^{+0.33}_{-0.30}$ & $7.01^{+0.05}_{-0.04}$ & $1.17^{+0.14}_{-0.11}$ \\
 &  &  & 5.0 & $750.1^{+167.8}_{-119.5}$ & $2.16^{+0.39}_{-0.36}$ & $7.02^{+0.05}_{-0.05}$ & $1.20^{+0.14}_{-0.12}$ \\
\hline
\hline
\multirow{2}{*}{} & \multirow{2}{*}{SN 2023rve} & \multirow{2}{*}{322} & 2.0 & $1380.7^{+234.2}_{-207.0}$ & $2.36^{+0.18}_{-0.17}$ & $6.78^{+0.03}_{-0.02}$ & $2.85^{+0.18}_{-0.16}$ \\
 &  &  & 5.0 & $1524.5^{+249.1}_{-245.5}$ & $2.80^{+0.20}_{-0.19}$ & $6.79^{+0.02}_{-0.02}$ & $2.96^{+0.16}_{-0.16}$ \\
\hline
\multirow{2}{*}{} & \multirow{2}{*}{SN 2015C} & \multirow{2}{*}{209} & 2.0 & $1000.1^{+125.0}_{-104.3}$ & $1.34^{+0.14}_{-0.13}$ & $7.63^{+0.02}_{-0.02}$ & $7.41^{+0.32}_{-0.29}$ \\
 &  &  & 5.0 & $1100.5^{+154.6}_{-128.8}$ & $1.59^{+0.17}_{-0.14}$ & $7.64^{+0.02}_{-0.02}$ & $7.57^{+0.33}_{-0.30}$ \\
\hline
\hline
\end{tabular}
\label{table:dustyfits}
\end{table*}

\section{Late-time bolometric luminosity with and without \ac{MIR}}
\label{app:Lbol_analysis}

\begin{figure*}[h!]
    \centering    \includegraphics[width=.95\textwidth]{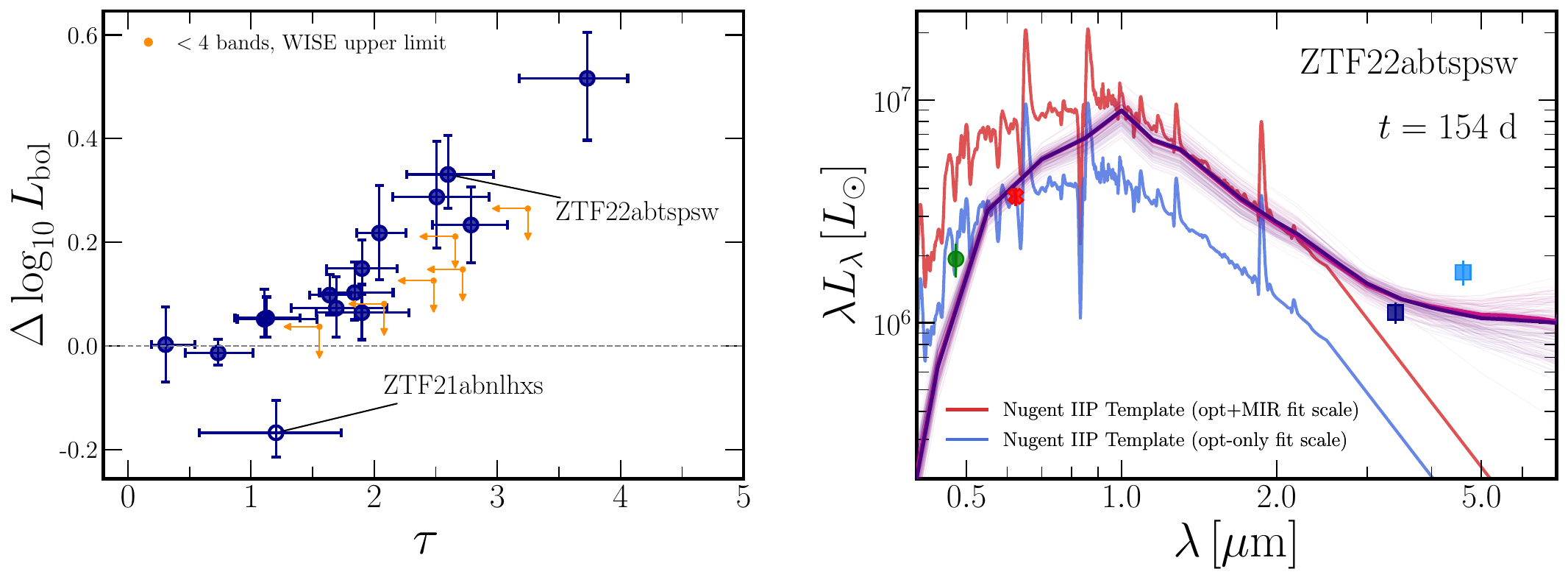}
    \caption{\textit{Left:} Logarithmic offset between late-time bolometric luminosity estimates including \ac{MIR} data and optical-only, $\Delta \log_{10} L_\text{bol}$, as a function of the \ac{MAP} \DUSTY\ optical depth, $\tau$, for the 15 \acp{SN} in our sample. The fallback candidate ZTF22abtspsw is highlighted as an example with both high $\tau$ and $\Delta \log_{10} L_\text{bol}$. The orange upper limits (along both axes) indicate sources with late-time optical detections without corresponding MIR counterparts, for which we can derive upper limits to $\tau$ and the bolometric correction as a control sample. \textit{Right:} Optical-to-\ac{MIR} \ac{SED} of ZTF22abtspsw at $t=154 \ \text{d}$ following the \DUSTY\ fit in Figure~\ref{fig:SEDs}. The optical-only fit (blue), scaled to match optical photometry alone, falls below the optical+\ac{MIR} fit (red), which incorporates NEOWISE photometry.}
    \label{fig:Lbol_analysis}
\end{figure*}

We compare our \ac{MIR}-flux inclusive bolometric luminosity estimates to estimates inferred with optical data alone. To compute the optical-only late-time luminosity, we fit a scale factor to the tail-phase $g$, $r$, and $i$ band photometry against the Nugent Type IIP spectral template at the corresponding epoch. We quantify the discrepancy between these two inferred late-time luminosity estimates by the logarithmic offset ($\Delta \log_{10} L_\text{bol}=\log_{10}L_\text{bol, opt+MIR} - \log_{10}L_\text{bol, opt}$). In Figure~\ref{fig:Lbol_analysis}, we show the offset as a function of \DUSTY~fit optical depths, along with an example of the two fits.

\section{Dust Location}
\label{app:dustorigin}
\begin{figure*}[h!]
    \centering    \includegraphics[width=.75\textwidth]{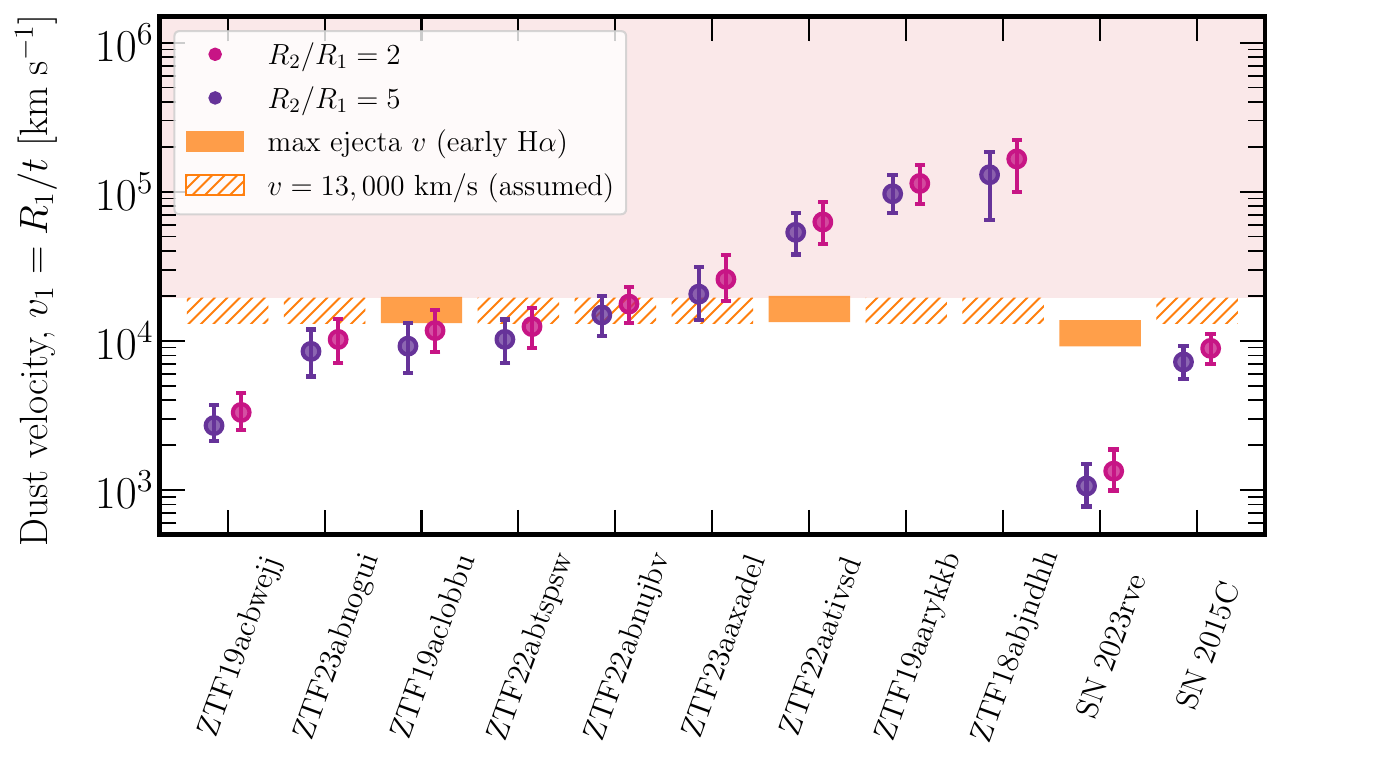}
    \caption{Velocity required to reach the inner dust-shell radius, $v_1=R_1/t$ (posterior median and 16th--84th percentiles), for $R_2/R_1=2$ (magenta) and $5$ (purple), for objects with significant dust ($\tau>1$ at $\geq 2\sigma$). Orange bands show the $v_\text{max}$: $1.0$--$1.5\times$ the highest H$\alpha$ absorption velocity from \citet{Das:2026a}, or from \citet{Rosowsky:2026} for SN\,2023rve (solid) or an assumed $13{,}000 \ \text{km/s}$ where no early spectrum exists (hatched). Points above an object's band place dust beyond the fastest ejecta, i.e., pre-existing circumstellar dust. The shaded region marks $v_1>1.5\times 13{,}000 \ \text{km/s}$.}
    \label{fig:v_analysis}
\end{figure*}

We use the \DUSTY\ fits to constrain dust location. For each posterior draw, we convert the inner radius of the dust shell, $R_1$, to a velocity, $v_1=R_1/t$, and compare it with the maximum ejecta velocity $v_\text{max}$ (Figure~\ref{fig:v_analysis}). We take  $v_\text{max}$ as the highest H$\alpha$ absorption velocity within 25\,d of explosion \citep{Das:2026a, Rosowsky:2026}, multiplied by 1.0--1.5. We assume $v_\text{max}=13{,}000~\mathrm{km\,s^{-1}}$ for objects without early H$\alpha$ absorption analysis \citep{GalYam2017}.

The majority of events show evidence for dust formed at the expected location of the outer ejecta or within it. For three objects with significant dust (ZTF18abjndhh, ZTF19aarykkb, and ZTF22aativsd), recovered velocities place dust beyond fastest \ac{SN} ejecta and implies pre-existing circumstellar dust heated by the \ac{SN}, rather than newly formed dust in the ejecta. Such dust should also redden the \ac{SN} during the earlier plateau phase, and is clearly evidenced by ZTF19aarykkb, which shows the reddest color plateau phase in our sample, consistent with circumstellar extinction (Figure \ref{fig:lightcurves}). ZTF18abjndhh has sparse coverage on the plateau but has red color at early phases; it is difficult to constrain its intrinsic plateau reddening and the same scenario may apply. While there is no clear evidence for reddening on the plateau of ZTF22aativsd, it is difficult to derive clear conclusions on this object due to its relatively low significance ($\lesssim 3\sigma$) of $\tau > 1$. The mid-plateau luminosities we adopted from \citet{Das:2026a} were calibrated on un-obscured \acp{SN}, meaning the positions of ZTF18abjndhh and ZTF19aarykkb in Figure~\ref{fig:Lbolcorrections} are uncertain.

\bibliography{dusty_tails}{}
\bibliographystyle{aasjournalv7}

\end{document}